# 2D Hidden Altermagnets and Emergent Edge Altermagnetism

Guoli Wu, Xu Wang, Ying Dai*, Baibiao Huang, Yandong Ma*

School of Physics, State Key Laboratory of Crystal Materials, Shandong University, Shandanan Street 27, Jinan 250100, China

*Corresponding author: daiy60@sina.com (Y.D.); yandong.ma@sdu.edu.cn (Y.M.)

## Abstract

Hidden altermagnetism—compensating opposite sector-wise spin splittings globally—is an emerging frontier, yet its intrinsic realization and boundary unlocking in reduced dimensions remain elusive. Here, combining spin-group theory with tight-binding modeling, we formulate a real-space criterion that separates altermagnetic connectors from cross-sector sewing operations and thereby establish intrinsic two-dimensional (2D) hidden altermagnets within a monolayer. We further show that dimensional reduction acts as a selective symmetry filter: an exact crystal-plane rule determines whether an edge retains the connector, the sewing operation, or neither, with connector-only edges realizing emergent edge altermagnetism through spin-orbit coupling. A systematic classification across 1421 collinear spin space groups, 448 spin layer groups (143 hosting 2D hidden altermagnets), and 36 edge types (18 hosting edge altermagnets) reveals a general dimensional hierarchy of symmetry-selected magnetic states. Illustrated in monolayer $FePS_3$, distinct edges drive spin currents or Edelstein spin accumulations, offering an electrical probe of boundary-selected magnetism.

# Introduction

Altermagnetism (AM) combines compensated collinear magnetic order with nonrelativistic momentum-dependent spin splitting, providing a route to spin-polarized electronic states without net magnetization [1–5]. Recently, hidden altermagnetism (HAM) has emerged as a distinct extension of this concept, in which local sectors host opposite altermagnetic spin splittings, yet global symmetry enforces their mutual compensation and keeps the overall band structure spin-degenerate [6–12]. [6–12]. Crucially, breaking this global symmetry at crystal boundaries can unmask the hidden order, as recently demonstrated by emergent surface AM on the two-dimensional (2D) facets of three-dimensional (3D) bulk magnets [13–19]. While this boundary route unlocks hidden spin polarization for field-free spin manipulation [13,14], existing paradigms remain predominantly anchored to 3D parent crystals or rely on interlayer coupling and local symmetry breaking in artificially stacked van der Waals multilayers [6-12].

As long-range magnetic order persists down to the monolayer limit [20,21], two fundamental questions naturally arise: Can HAM exist intrinsically within a single monolayer, and how does dimensional reduction govern its manifestation at one-dimensional (1D) boundaries? Addressing these questions faces two major bottlenecks. First, distinguishing HAM from conventional antiferromagnets requires rigorously separating the symmetries responsible for sector-wise spin splitting from those enforcing global compensation—yet a unified spin-group framework enabling their systematic classification from 3D bulk to 2D layers is still lacking. Second, how a specific edge orientation selectively filters parent symmetries to determine the magnetic character of the resulting 1D boundary remains unexplored. Resolving these challenges would not only establish an intrinsic monolayer platform for hidden spin physics, but also provide a symmetry principle for controlling low-dimensional magnetism through boundary geometry alone.

In this Letter, combining spin-group symmetry theory with minimal tight-binding modeling, we establish intrinsic 2D HAM and demonstrate emergent edge AM. By formulating a real-space operator criterion separating altermagnetic connectors from cross-sector sewing operations, we show that opposite spin-splitting sectors can be globally compensated entirely within a single monolayer. Upon dimensional reduction, an exact crystal-plane rule dictates whether an edge retains the connector, the sewing operation, or neither, yielding edge altermagnetic, $\boldsymbol{t}T$-antiferromagnetic (AFM), or ferrimagnetic (FIM) states, respectively. In edge altermagnets, where only the connector is retained, spin-orbit coupling (SOC) unlocks a 1D altermagnet-type spin texture. A systematic census across all 1421 collinear spin space groups (cSSGs), 448 collinear spin layer groups (cSLGs), and 36 single-edge types identifies 143 layer groups hosting intrinsic 2D HAM and 18 boundary types supporting edge AM, establishing a universal dimensional hierarchy. Finally, using first-principles calculations on exfoliable monolayer $FePS_3$ [21, 22, 23], we demonstrate that distinct edge terminations selectively activate spin currents or Edelstein spin accumulations, offering a direct electrical probe of boundary-selected magnetism.

## Results and Discussion

Global spin degeneracy alone cannot distinguish conventional AFM from HAM. The decisive criterion lies in how symmetry operations connect magnetic sites in real space. Although collinear magnets accommodate diverse real-space patterns (such as Néel, stripe and zigzag orders) around a common spin-quantization axis, any operation $g = [U \parallel \{R|\boldsymbol{t}\}]$ of cSSG acts on the signed moments $\mu_x$ purely through a spin character $\chi_g = \pm 1$, $\mu_{gx} = \chi_g \mu_x$. Spin-preserving operations ($\chi_g = +1$) form a normal subgroup $H$, whereas spin-flipping operations ($\chi_g = -1$) form the disjoint coset $aH$ connecting antiparallel sublattices. Within this spin-flipping coset, each operation is classified by the trace of its spatial linear part $R_g \in O(d)$ in $d$ dimensions:

$$g \mapsto \begin{cases} S, & |\mathrm{tr}R| = d, \\ A, & |\mathrm{tr}R| < d. \end{cases} \quad (1)$$

Equality holds precisely when $R = \pm I_d$ is scalar (including horizontal reflection $M_z$ and normal rotation $C_{2z}$ for $d = 2$), identifying sewing operations $S$. Combining with collinear spin-only symmetry $[\bar{C}_2 \parallel T]$, any $S$ pairs opposite-spin states at the same momentum $\boldsymbol{k}$, enforcing global spin degeneracy without SOC. Conversely, operations with $|\mathrm{tr}R| < d$ act nonscalarly in space and serve as altermagnetic connectors $A$, imparting the directional momentum selectivity underlying AM (see **Sec. S1** of the Supplemental Material [24]).

To resolve the local structural units carrying this directional spin splitting, let $T_{\text{same}}$ be the normal subgroup of spin-preserving translations ($\chi_g = +1, R_g = I_d$). Fixing a connector $A$ uniquely partitions the magnetic sites into disjoint periodic subsectors $\mathcal{C}_i$, defined as the set of magnetic sites forming the orbits of the subgroup generated by $A$ and $T_{\text{same}}$:

$$\mathcal{C}_i = \{tA^n x_i : t \in T_{\text{same}},\, n \in \mathbb{Z}\}. \quad (2)$$

where $x_i$ is a representative magnetic site of sector $i$. Multiple sectors arise whenever $A$ and $T_{\text{same}}$ do not connect all magnetic sites. Within each magnetic primitive cell, the action of $A$ induces a bijection between positive-moment and negative-moment representatives of $\mathcal{C}_i$ (up to translations in $T_{\text{same}}$), guaranteeing intra-sector magnetic compensation ($\sum_{x \in \mathcal{C}_i}^{\text{cell}} \mu_x = 0$). In momentum space, defining the sector-projected spin contrast $D_i(\boldsymbol{k}, E) = \rho_{i,\uparrow}(\boldsymbol{k}, E) - \rho_{i,\downarrow}(\boldsymbol{k}, E)$ from the sector-projected weights $\rho_{i,s}(\boldsymbol{k}, E)$, the spin-only symmetry and $A$ enforces $D_i(-\boldsymbol{k}, E) = D_i(\boldsymbol{k}, E)$ and the altermagnetic sign reversal $D_i(R_A \boldsymbol{k}, E) = -D_i(\boldsymbol{k}, E)$. Crucially, because the scalar spatial part $R_S$ commutes with $R_A$, the commutator $SAS^{-1}A^{-1}$ belongs to $T_{\text{same}}$($SAS^{-1} = tA$ with $t \in T_{\text{same}}$). Together with $ST_{\text{same}}S^{-1} = T_{\text{same}}$, conjugation by $S$ preserves the subgroup generated by $A$ and $T_{\text{same}}$, ensuring that $S$ maps complete sectors onto complete sectors via a permutation $\pi_S$, $S\mathcal{C}_i = \mathcal{C}_{\pi_S(i)}$.

Moreover, since $S^2 \in T_{\text{same}}$ and each sector is closed under $T_{\text{same}}$, this permutation is an involution ($\pi_S^2 = \text{id}$) that reverses the sector spin contrast, $D_{\pi_S(i)}(\boldsymbol{k}, E) = -D_i(\boldsymbol{k}, E)$ (see **Sec. S1** of the Supplemental Material [24]). Each sewing operation therefore acts on a given sector in one of two ways: a same-sector sewing ($S_s$, $\pi_S(i) = i$) maps the sector onto itself and forces $D_i(\boldsymbol{k}, E) = 0$, reducing the state to conventional AFM; whereas a cross-sector sewing ($S_c$, $\pi_S(i) = j \neq i$) exchanges two distinct sectors, allowing opposite altermagnetic spin contrasts ($D_j = -D_i \neq 0$) to survive locally while canceling in the global spectrum. HAM emerges precisely when symmetry-related sectors are linked by $S_c$ in the absence of any $S_s$ that would trivialize their internal spin splitting.

Crucially, this operator criterion reveals why HAM can exist intrinsically in two dimensions: whenever both the connector $A$ and the cross-sector sewing $S_c$ act entirely in-plane, opposite spin-splitting sectors are generated and compensated within a single monolayer. To demonstrate how this real-space criterion governs the microscopic electronic spectrum, we construct a minimal single-orbital tight-binding model on a honeycomb monolayer with collinear zigzag order [**Fig. 1(a)**]—a representative prototype among the diverse 2D HAM classes identified below. Here, the mirror connector $A = [C_2 \parallel m]$ generates two compensated magnetic sectors, $M$ (gray) and $N$ (white), whereas the in-plane translation $S_c = [C_2 \parallel \boldsymbol{t}]$ exchanges them by mapping an opposite-spin partner in the other sector. The model includes real spin-independent hoppings and neglects SOC:

$$H(\boldsymbol{k}) = t_x\tau_x + t_y\tau_y + \delta\tau_z + J\rho_z\tau_z\sigma_z + t_c\rho_x\tau_x. \quad (3)$$

The Pauli matrices $\rho, \tau, \sigma$ act on sectors, sublattices and spin space, respectively. Here, $t_x = (v + w)\cos(k_y/2)$ and $t_y = (v - w)\sin(k_y/2)$ arise from intra-sector opposite-sublattice hoppings v and w, $t_c = 2t_d\cos(k_x/2)$ describes the inter-sector coupling $t_d$, $J$ is the onsite exchange, and $\delta = \lambda \sin k_x \sin k_y$ captures the intra-sublattice hopping anisotropy (see **Sec. S2** of the Supplemental Material [24]; hopping paths and parameters are given in **Fig. S1** and **Table S1**). In the decoupled-sector limit ($t_d = 0$), the sector-resolved dispersions are:

$$E_{\eta s}^{\pm}(\boldsymbol{k}) = \pm \sqrt{t_x^2 + t_y^2 + \delta^2 + J^2 + 2\eta s J\delta}, \quad (4)$$

where $\eta = +1$ $(-1)$ labels $M$ ($N$) and $s = \pm 1$ denotes spin. The cross term $2\eta s J\delta$ couples $J$ to $\delta$, lifting spin degeneracy away from the nodal lines $k_x$, $k_y$ = 0, π. Controlled by $\eta s$, sectors $M$ and $N$ develop opposite altermagnetic splittings, $E_{N,s}^{\pm}(\boldsymbol{k}) = E_{M,-s}^{\pm}(\boldsymbol{k})$ [**Fig. 1(b)**]. Turning on a finite inter-sector coupling ($t_d \neq 0$) hybridizes the two sectors, yet $S_c$—represented by $\rho_x\sigma_x$—commutes with $H$ and flips spin while exchanging $M$ and $N$ at fixed $\boldsymbol{k}$. Consequently, exact opposite-spin degeneracy is restored across the entire 2D Brillouin zone [**Fig. 1(c)**], while nonzero opposite altermagnetic contrasts ($D_i(\boldsymbol{k}, E) = -D_j(\boldsymbol{k}, E)$) persist within the sector-projected spectral weights. In direct confirmation of our real-space criterion, this proves that the monolayer is not a trivial AFM but a genuine intrinsic 2D HAM.

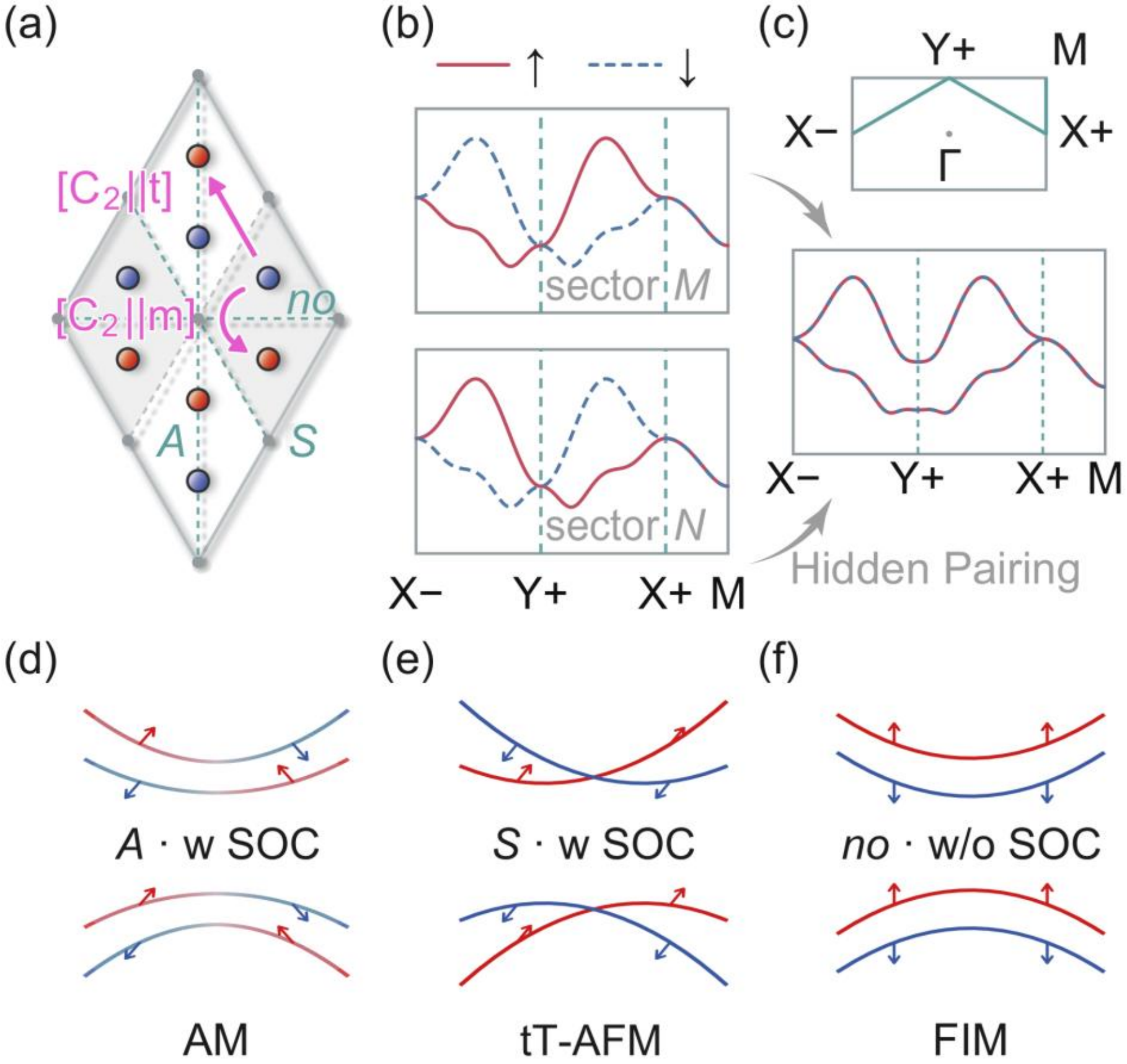

**Figure 1.** 2D HAM and edge selection in a zigzag monolayer. (a) Zigzag order with compensated sectors $M$ and $N$; red/blue spheres indicate opposite moments. The mirror connector $[C_2 \parallel m]$ acts within each sector, while the half-translation sewing $[C_2 \parallel \boldsymbol{t}]$ exchanges them. Class-*A*, Class-*S* and Class-*no* edges (dashed lines) retain the connector, sewing, or neither, respectively. (b) Decoupled-sector tight-binding band showing opposite spin splitting in $M$ and $N$ sectors. (c) Globally spin-degenerate tight-binding bands with intersector coupling; the inset shows the Brillouin zone. Schematic edge bands for (d) edge AM with SOC, (e) edge $\boldsymbol{t}T$-AFM with SOC, and (f) edge FIM without SOC.

To explicitly unmask this hidden order, dimensional reduction to a 1D boundary acts as an exact geometric symmetry filter on the parent 2D state. A straight edge defined by a primitive in-plane normal $q = (h, k)$ retains a parent operation $g = [U \parallel \{R|\boldsymbol{t}\}]$ only if it preserves the edge orientation, requiring $qR = q$ and $q \cdot \boldsymbol{t} \in \mathbb{Z}$.

For the mirror connector $A$, this geometric condition is satisfied only on the finitely many cuts $q = \pm q_m$ invariant under its reflection (see **Sec. S3** of the Supplemental Material [24]); these specific orientations are designated as Class-*A* edges [**Fig. 1(d)**]. Without SOC, the surviving spin-flipping mirror reverses the 1D momentum $\boldsymbol{k}$. Combined with the collinear spin-only symmetry $[\bar{C}_2 \parallel T]$, which also reverses $\boldsymbol{k}$ but preserves spin, it enforces opposite-spin pairing at the same $\boldsymbol{k}$, leaving the edge bands spin degenerate. However, introducing SOC breaks $[\bar{C}_2 \parallel T]$. The surviving connector $A$ now relates $\boldsymbol{k}$ and $\boldsymbol{-k}$ with opposite spin components; for moments perpendicular to the mirror normal, this explicitly unlocks a 1D altermagnet-like splitting, termed edge AM.

Alternatively, an edge may selectively retain the translation sewing $S_{\mathrm{c}} = [C_2 \parallel \boldsymbol{t}]$—defining a Class-$S$ boundary [**Fig. 1(e)**]—which requires $q \cdot \boldsymbol{t} \in \mathbb{Z}$ (see **Sec. S3** of the Supplemental Material [24]). Because $2\boldsymbol{t}$ is a same-spin lattice vector, this survival condition depends strictly on $q \bmod 2 \in \mathbb{Z}_2^2$ and holds for exactly one nonzero class $q_S$. Under SOC, this retained sewing operation manifests as the antiunitary symmetry $\boldsymbol{t}T$. By relating opposite momenta and spins, $\boldsymbol{t}T$ enforces a Kramers doublet strictly at $\boldsymbol{k} = 0$ ($\Gamma$) but permits spin splitting at generic $\boldsymbol{k}$, producing an edge $\boldsymbol{t}T$-AFM state.

This exact crystal-plane rule completely classifies every rational edge direction: an edge is Class-$S$ if $q$ mod $2 = q_S$; Class-$A$ if not $S$ but $q = \pm q_m$; and Class-*no* in all other cases (see **Sec. S3.2** of the Supplemental Material [24]). In Class-*no* edges, where neither $A$ nor $S_{\mathrm{c}}$ survives, the macroscopic compensation between sectors is geometrically lifted. Consequently, the bands split even without SOC, yielding an uncompensated FIM boundary [**Fig. 1(f)**]. Ultimately, these distinct descendant states demonstrate how selectively breaking boundary symmetries translates the orientation of an intrinsic 2D HAM into fundamentally different 1D magnetic spectra—most notably, unlocking the emergent edge AM.

Because our real-space operator criterion and boundary symmetry-filtering rule rely solely on spin-group symmetries, they apply universally across crystallographic families and dimensions. To map out the complete dimensional landscape of HAM and its boundary descendants, we implement these criteria into a rigorous group-theoretical screening pipeline (**Fig. 2**, left). The algorithm first tests for an AM connector $A$ to define the sector decomposition, and subsequently evaluates the sewing operations: the presence of $S_{\mathrm{c}}$ in the absence of $S_{\mathrm{s}}$ uniquely identifies HAM. Conversely, any $S_{\mathrm{s}}$ trivializes the spin splitting to AFM; $A$ alone yields AM; $S$ alone yields AFM; and the absence of both gives FM/FIM.

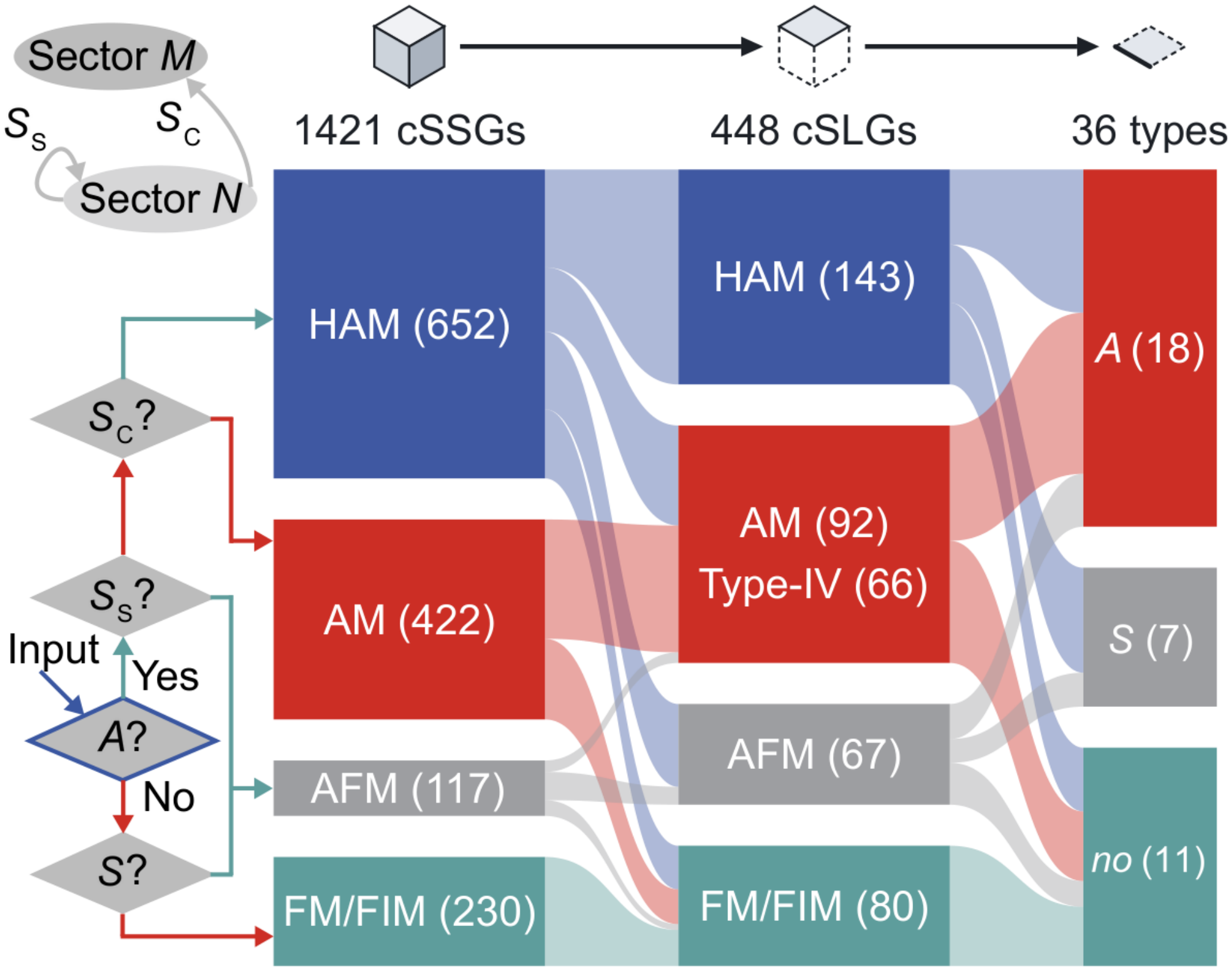

**Figure 2.** Group-theoretical classification and universal dimensional genealogy of collinear magnets. Left: screening pipeline evaluating the altermagnetic connector $A$ and sewing operation $S$. The inset distinguishes same-sector $S_s$ from cross-sector $S_c$, with the latter uniquely identifying HAM. Right: Symmetry-filtered inheritance mapping 1421 3D cSSGs through 448 2D cSLGs down to 36 embedded 1D edge types. Node heights indicate group or edge-type counts on independent scales. Connecting ribbons inherit the parent-state color, with widths independently normalized at each endpoint to quantify the exact parent–descendant relations (**Sec. S3.1** of the Supplemental Material [24]).

Applying this pipeline to all 1421 3D cSSGs [25–27] identifies 652 HAM-capable parent groups, alongside 117 AFM, 422 AM, and 230 ferromagnetic or FIM (FM/FIM) groups. This census reveals that a vast majority of 3D symmetry groups conventionally classified as AFM actually admit hidden-altermagnetic structures, wherein $A$ and $S_c$ pair opposite-spin sites within and between sectors, respectively. Isolating a finite-thickness 2D slab additionally retains face-exchanging symmetries and can even introduce emergent layer symmetries absent from the 3D parent. Crucially, because geometric slab truncation can eliminate but never create HAM ingredients (see **Sec. S3** of the Supplemental Material [24]), intrinsic 2D HAM is ultimately governed by the isolated layer’s own symmetry group.

To capture all intrinsic 2D magnetic symmetries, we apply our screening pipeline directly to the complete set of all 448 cSLGs [28], identifying 143 HAM-capable groups, 67 AFM, 92 AM, 66 type-IV, and 80 FM/FIM groups (**Table S2** and **Sec. S4** of the Supplemental Material [24]). The emergence of the type-IV category reflects how restricting momentum to two dimensions changes the spin-pairing role of spatial symmetries. Specifically, spin-flipping horizontal mirrors or normal-axis twofold rotations can enforce spin degeneracy throughout the 2D Brillouin zone [29]. The 36 embedded boundary types derived from the cSLGs comprise 18 Class-*A* (edge AM), 7 Class-*S* ($\boldsymbol{t}T$-AFM), and 11 Class-*no* (FIM) terminations (**Figs. S2 and S3**). As mapped in **Fig. 2**, this comprehensive dimensional genealogy traces how magnetic classes are selectively filtered and inherited from 3D bulks through 2D layers down to 1D edges—notably confirming that ideal slab inheritance never generates 2D HAM from non-HAM parents—with ribbon widths independently normalized to the number of distinct parent–descendant relations at each endpoint (see **Sec. S3.1** of the Supplemental Material [24]).

To anchor this dimensional hierarchy in an experimentally accessible material, we examine monolayer $FePS_3$, an exfoliable van der Waals magnet [21, 22, 23]. In its honeycomb network of edge-sharing $FeS_6$ octahedra enclosing central P–P dimers [**Fig. 3(a)**], our structural optimization yields orthogonal lattice constants $a = 10.374$ and $b = 5.971$ Å, consistent with experiments [30, 31]. Total-energy comparisons confirm zigzag order as the magnetic ground state (**Table S3**), with local moments of $\sim 3.5\,\mu_{\mathrm{B}}$ per Fe aligned along the out-of-plane easy axis [21, 32] (**Fig. S5**).

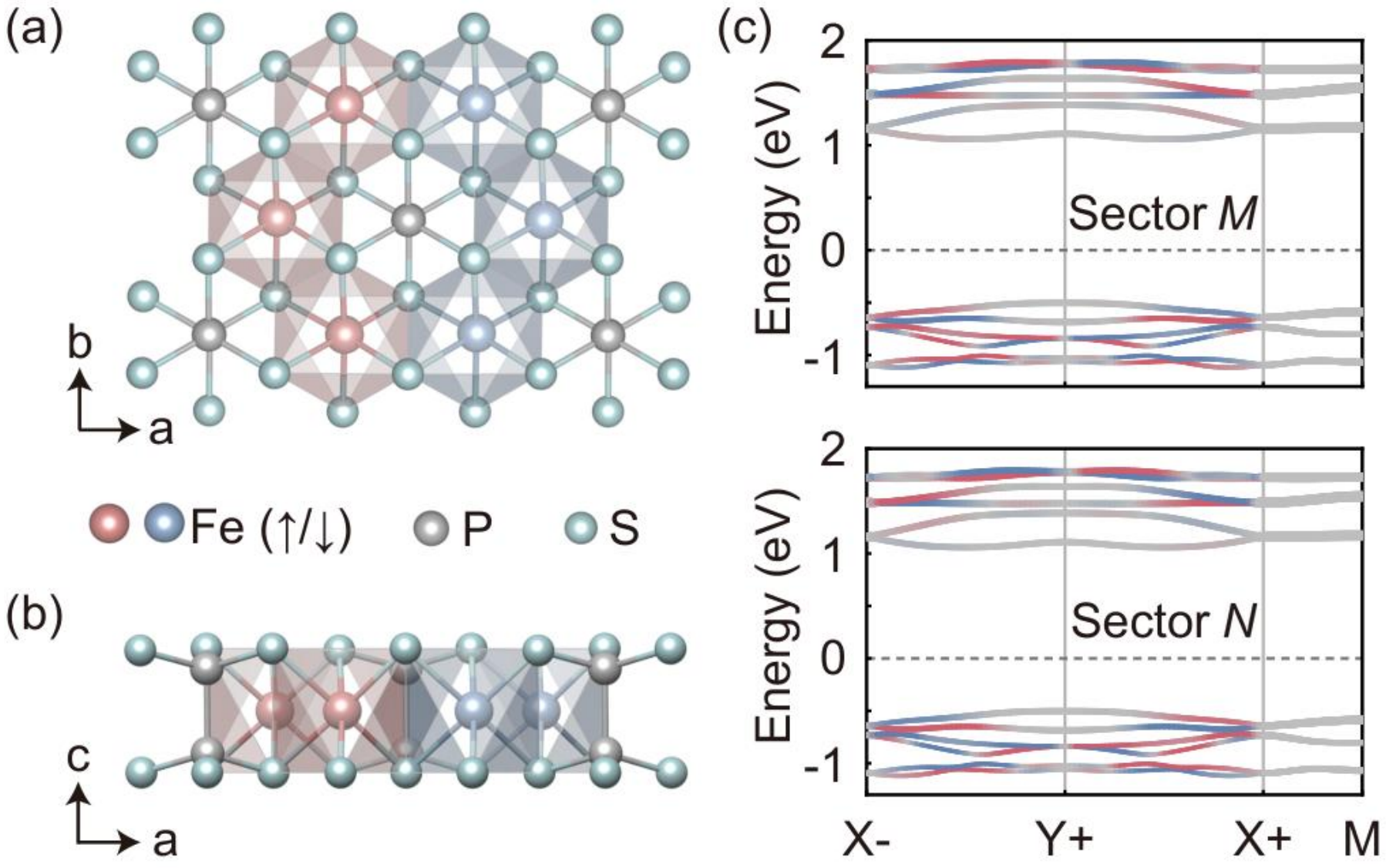

**Figure 3.** Intrinsic 2D HAM in monolayer $FePS_3$. (a) Top and (b) side views of the zigzag monolayer showing opposite-moment Fe atoms (red/blue) partitioned into in-plane compensated sectors $M$ and $N$ within a single atomic layer. (c) Sector-resolved non-SOC bands for $M$ (upper) and $N$ (lower): red/blue (gray) encode opposite (zero) sector spin polarization $p_\beta$, respectively, and linewidth denotes total projection weight.

Crucially, monolayer $FePS_3$ realizes our real-space HAM criterion entirely within a single atomic layer. While an idealized centrosymmetric reference would retain a same-sector $PT$ sewing ($S_s$) that enforces conventional AFM, intrinsic spin-lattice coupling induces anisotropic lattice distortions [32] that offset the Fe sublattice relative to the P-S framework, breaking the inversion symmetry [33, 34]. This removes $S_s$ while leaving intact both the mirror connector $A = [C_2 \parallel m_a]$ (normal to $\boldsymbol{a}$), which links opposite moments within sectors $M$ and $N$, and the cross-sector half-translation sewing $S_{\mathrm{c}} = [C_2 \parallel \boldsymbol{t}]$ with $\boldsymbol{t} = (\boldsymbol{a} + \boldsymbol{b})/2$, which exchanges $M$ and $N$ to preserve global spin degeneracy without SOC (**Fig. S4**). Together, these two operations generate cSSG 7.8.2.1 (see **Secs. S5.3–S5.4** of the Supplemental Material [24]). Because all symmetry-connected Fe sites reside within one monolayer [**Fig. 3(b)**], this hidden order requires no interlayer sewing and is strictly intrinsic 2D HAM.

This real-space compensation manifests directly as hidden sector-resolved spin polarization in the non-SOC band structure [**Fig. 3(c)**]. Projecting the monolayer eigenstates onto opposite-moment Fe sites within each sector $\beta = M, N$ gives the spin-resolved weights $W_{\beta,\uparrow}$ and $W_{\beta,\downarrow}$, defining the sector spin polarization $p_\beta$:

$$p_\beta = \frac{W_{\beta,\uparrow} - W_{\beta,\downarrow}}{W_{\beta,\uparrow} + W_{\beta,\downarrow}}. \quad (5)$$

encoded by color in **Fig. 3(c)** (with linewidth denoting $W_{\beta,\uparrow} + W_{\beta,\downarrow}$). Within each sector, the mirror connector $A$ imposes an alternating spin-polarization texture, $p_\beta(m_a \boldsymbol{k}) = -p_\beta(\boldsymbol{k})$, while the cross-sector sewing $S_{\mathrm{c}}$ imposes exact inter-sector cancellation at fixed momentum, $p_N(\boldsymbol{k}) = -p_M(\boldsymbol{k})$, which is the direct spectroscopic fingerprint of intrinsic 2D HAM.

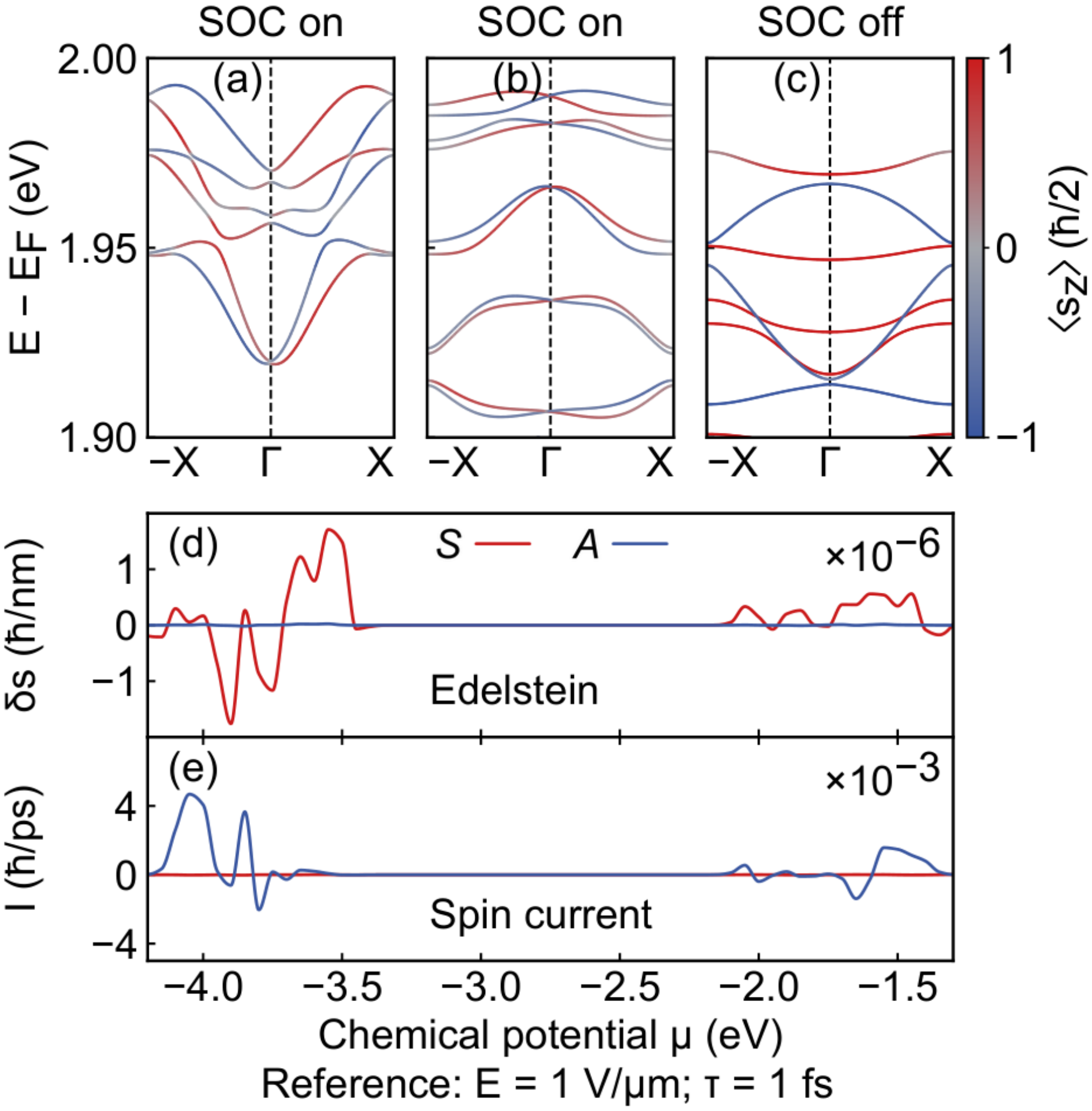

**Figure 4.** Boundary-selected 1D edge magnetism and mutually exclusive electrical spin responses in monolayer $FePS_3$. (a–c) Wannier-derived bands for (a) Class-*A* (010) edge AM (SOC on), (b) Class-*S* (310) edge $\boldsymbol{t}T$-AFM (SOC on), and (c) Class-*no* (120) edge FIM (SOC off). Color encodes the out-of-plane spin expectation value $<s_z>$, faded by edge-localization weight. (d) Current-induced Edelstein spin density $\delta s$ and (e) conventional spin-transport rate $I$, polarized along the mirror normal m, for Class-*A* (blue) and Class-*S* (red) ribbons at reference field $E = 1$ V/μm along the edge and relaxation time $\tau = 1$ fs, demonstrating orthogonal symmetry-selected channels.

Cutting monolayer $FePS_3$ along different rational crystal planes directly validates our geometric symmetry filter [**Fig. 4(a)-(c)**]. Indexed in the orthogonal cell of **Fig. 3(a)**, the $(010)$ cut retains the mirror connector $m_a$ while breaking the half-translation ($q \cdot \boldsymbol{t}_g = 1/2 \notin \mathbb{Z}$) (see **Sec. S3.2** of the Supplemental Material [24]), realizing a Class-*A* edge; turning on SOC unlocks 1D edge-AM spectrum with opposite out-of-plane spin projections at mirror-related momenta [**Fig. 4(a)**]. By contrast, the $(310)$ cut preserves the sewing translation ($q \cdot \boldsymbol{t}_g = 2 \in \mathbb{Z}$), forming Class-*S* ($\boldsymbol{t}T$-AFM) edge where SOC preserves Kramers doublets at $\Gamma$ while allowing spin splitting at generic $\boldsymbol{k}$ [**Fig. 4(b)**] [35]. Breaking both symmetries, the $(120)$ Class-*no* edge develops uncompensated FIM spin splitting even without SOC [**Fig. 4(c)**].

Notably, ideal Class-*A* and Class-*S* edges are both spin degenerate without SOC (**Fig. S6**), and both can display $k$-odd out-of-plane spin textures with SOC, posing the practical question of how to distinguish edge AM from edge $\boldsymbol{t}T$-AFM experimentally. Remarkably, their distinct surviving symmetries select mutually exclusive electrically driven spin responses from the same 2D parent. Under SOC, the electronic spin can tilt away from the out-of-plane Néel axis, acquiring a component $s_m$ along the mirror normal $m$. Because spin is an axial vector, the mirror retained by Class-*A* edge leaves $s_m$ invariant under $\boldsymbol{k} \rightarrow -\boldsymbol{k}$, whereas the antiunitary sewing $\boldsymbol{t}T$ retained by Class-*S* edge reverses it:

$$A:\ s_m(-k) = +s_m(k), \qquad S:\ s_m(-k) = -s_m(k). \quad (6)$$

These relations are symmetry constraints on each edge state, which is localized within a few rows of the boundary. In Class-*A*, the mirror fixes the sign of $s_m$ within each pair of antiparallel sublattices that it exchanges, but it does not relate different rows, so no symmetry forces the net $s_m$ to cancel; its magnitude is set quantitatively by the Hamiltonian and the SOC strength. An electric field along the edge shifts carrier occupations oppositely at $\boldsymbol{k}$ and $-\boldsymbol{k}$ ($v(-\boldsymbol{k}) = -v(\boldsymbol{k})$). On the Class-*A* (edge AM) boundary, the $\boldsymbol{k}$-even $s_m$ cancels any net spin accumulation while pairing with the $\boldsymbol{k}$-odd band velocity to drive a spin current polarized along $m$—which furthermore reverses upon switching the Néel vector (**Sec. S6.2** of the Supplemental Material [24]). Conversely, on the Class-*S* ($\boldsymbol{t}T$-AFM) boundary, the $\boldsymbol{k}$-odd $s_m$ cancels the spin current and instead accumulates into a net current-induced spin density—the Edelstein response [36–38]. Quantitative Wannier transport calculations confirm this orthogonal channel selection [**Fig. 4(d,e)**]: at E=1V/μm and $\tau = 1$ fs, Class-*A* edge generates a spin-transport rate reaching $5.6 \times 10^{-4}\hbar/$ps with suppressed spin density, whereas Class-*S* edge develops a spin accumulation up to $1.7 \times 10^{-6}\hbar/$nm with suppressed spin current (see **Sec. S6.2** of the Supplemental Material for the response calculation). Thus, electrically probing differently oriented edges of a single monolayer provides a direct, symmetry-selective readout of boundary-unlocked magnetism.

## Conclusion

In summary, we have established intrinsic 2D HAM and revealed how dimensional reduction unlocks emergent 1D edge AM. By separating altermagnetic connectors from same-sector and cross-sector sewing operations in real space, we demonstrate that opposite spin-splitting sectors can be generated and globally compensated entirely within a single monolayer. Upon dimensional reduction, an exact crystal-plane rule acts as a selective symmetry filter: connector-only edges unlock 1D edge altermagnetism via SOC, distinct from sewing-retaining $\boldsymbol{t}T$-AFM and uncompensated FIM boundaries. Our exhaustive census across 1421 cSSGs, 448 cSLGs (143 hosting 2D HAM), and 36 edge types (18 hosting edge AM) confirms that this symmetry-selected dimensional hierarchy is general to collinear magnets. Illustrated in exfoliable monolayer $FePS_3$, probing spin-resolved spectra or mutually exclusive electrical responses—conventional spin currents versus Edelstein spin accumulations—across differently oriented edges of one crystal establishes boundary geometry as a direct design principle for low-dimensional spintronics.

## Acknowledgments

This work is supported by the National Natural Science Foundation of China (Nos. 12274261 and 12674305), Taishan Scholar Program of Shandong Province, Distinguished Young and Middle-aged Scholar of Shandong University, and Shandong Province Fundamental Research Zone (TQ012025003).

## Data availability

All data needed to evaluate the conclusions of this work can be found in the Supplemental Material.

## Reference

[1] S. Hayami, Y. Yanagi, and H. Kusunose, Momentum-Dependent Spin Splitting by Collinear Antiferromagnetic Ordering, J. Phys. Soc. Jpn. 88, 123702 (2019).

[2] L.-D. Yuan, Z. Wang, J.-W. Luo, E. I. Rashba, and A. Zunger, Giant momentum-dependent spin splitting in centrosymmetric low-$Z$ antiferromagnets, Phys. Rev. B 102, 014422 (2020).

[3] L. Šmejkal, J. Sinova, and T. Jungwirth, Beyond Conventional Ferromagnetism and Antiferromagnetism: A Phase with Nonrelativistic Spin and Crystal Rotation Symmetry, Phys. Rev. X 12, 031042 (2022).

[4] J. Krempaský et al., Altermagnetic lifting of Kramers spin degeneracy, Nature 626, 517 (2024).

[5] Q. Liu, X. Dai, and S. Blügel, Different facets of unconventional magnetism, Nat. Phys. 21, 329 (2025).

[6] J. Matsuda, H. Watanabe, and R. Arita, Multiferroic Collinear Antiferromagnets with Hidden Altermagnetic Spin Splitting, Phys. Rev. Lett. 134, 226703 (2025).

[7] Y. Huang, Y. Zheng, S. A. Yang, and Y. Lu, Hidden and visible altermagnetism by local symmetry breaking in stacked antiferromagnetic layers, Phys. Rev. B 114, L140410 (2026).

[8] T. Zhang, L. Yuan, J. M. Rondinelli, H. A. Fertig, and S. Zhang, Tunable Hidden Altermagnetic Spin Splitting in Layered Ruddlesden–Popper Oxides, Nano Lett. 26, 2778 (2026).

[9] S.-D. Guo, C.-X. Chai, D.-C. Liang, F.-R. Fan, and Y. Liu, Distinguishing apparent and hidden altermagnetism via uniaxial strain in $CsV_2Te_2O$-family, Phys. Rev. B 114, 144412 (2026).

[10] Q. N. Meier, A. Carta, C. Ederer, and A. Cano, Net and Compensated Altermagnetism from Staggered Orbital Order: Layer-Dependent Spin Splitting in $Sr_{n+1}Cr_nO_{3n+1}$, Phys. Rev. Lett. 136, 116705 (2026).

[11] G. Yang et al., Observation of hidden altermagnetism in $Cs_{1-\delta}V_2Te_2O$, arXiv:2512.00972 (2025).

[12] X. Zhang, Q. Liu, J.-W. Luo, A. J. Freeman, and A. Zunger, Hidden spin polarization in inversion-symmetric bulk crystals, Nat. Phys. 10, 387 (2014).

[13] Y. Hu, P. Zhou, B. Pan, S. Liu, B. Zhou, and L. Sun, Emergent Surface Altermagnetism, Phys. Rev. Lett. 137, 116705 (2026).

[14] C. Lange, R. Jaeschke-Ubiergo, A. Chakraborty, X. H. Verbeek, L. Šmejkal, J. Sinova, and A. Mook, Emergent Altermagnetism at Surfaces of Antiferromagnets: Full Symmetry Classification and Material Identification, Phys. Rev. X 16, 031066 (2026).

[15] E. Şaşıoğlu, I. Mertig, and S. Lounis, $d$-wave surface altermagnetism in centrosymmetric collinear antiferromagnets, Phys. Rev. B 114, L020406 (2026).

[16] S. Sorn, C. Singh, L. Plucinski, G. Bihlmayer, Y. Mokrousov, and W. Wulfhekel, Projected altermagnetism by symmetry reduction at surfaces and in thin films, arXiv:2606.18964 (2026).

[17] K. D. Belashchenko, Roughness-robust surface altermagnetism in $PT$ antiferromagnets, arXiv:2606.11128 (2026).

[18] V. Leeb, P. d’Ornellas, F. de Juan, and A. G. Grushin, Topologically Protected Surface Altermagnetism on Antiferromagnets, arXiv:2602.10108 (2026).

[19] R. Chen, B. Zhou, and D.-H. Xu, Topological surface altermagnets in SSH-stacked magnetic layers, arXiv:2608.07099 (2026).

[20] K. S. Burch, D. Mandrus, and J.-G. Park, Magnetism in two-dimensional van der Waals materials, Nature 563, 47 (2018).

[21] J.-U. Lee, S. Lee, J. H. Ryoo, S. Kang, T. Y. Kim, P. Kim, C.-H. Park, J.-G. Park, and H. Cheong, Ising-Type Magnetic Ordering in Atomically Thin $FePS_3$, Nano Lett. 16, 7433 (2016).

[22] X. Wang et al., Raman spectroscopy of atomically thin two-dimensional magnetic iron phosphorus trisulfide ($FePS_3$) crystals, 2D Mater. 3, 031009 (2016).

[23] Z. Cheng, T. A. Shifa, F. Wang, Y. Gao, P. He, K. Zhang, C. Jiang, Q. Liu, and J. He, High-Yield Production

of Monolayer $FePS_3$ Quantum Sheets via Chemical Exfoliation for Efficient Photocatalytic Hydrogen Evolution, Adv. Mater. 30, 1707433 (2018).

[24] See Supplemental Material at [URL to be inserted by the publisher] for the strict definitions, the dimensional-restriction formalism and its proofs, the complete 3D $\rightarrow$ 2D and 2D $\rightarrow$ 1D censuses, the model, first-principles and Wannier details, the response operators and normalization, and the numerical validity windows (2026).

[25] X. Chen, J. Ren, Y. Zhu, Y. Yu, A. Zhang, P. Liu, J. Li, Y. Liu, C. Li, and Q. Liu, Enumeration and Representation Theory of Spin Space Groups, Phys. Rev. X 14, 031038 (2024).

[26] Z. Xiao, J. Zhao, Y. Li, R. Shindou, and Z.-D. Song, Spin Space Groups: Full Classification and Applications, Phys. Rev. X 14, 031037 (2024).

[27] Y. Jiang, Z. Song, T. Zhu, Z. Fang, H. Weng, Z.-X. Liu, J. Yang, and C. Fang, Enumeration of Spin-Space Groups: Toward a Complete Description of Symmetries of Magnetic Orders, Phys. Rev. X 14, 031039 (2024).

[28] Z. Zhang, G.-B. Liu, M. Tian, R.-W. Zhang, Z.-M. Yu, and Y. Yao, Spin layer groups and their corepresentations, arXiv:2605.25484 (2026).

[29] M. Tian, C. Cui, Z. Zhang, J. Duan, W. Feng, and R.-W. Zhang, Symmetry Classification of Altermagnetism and Emergence of Type-IV Magnetism in Two Dimensions, Phys. Rev. Lett. 136, 206701 (2026).

[30] G. Ouvrard, R. Brec, and J. Rouxel, Structural determination of some $MPS_3$ layered phases (M = Mn, Fe, Co, Ni and Cd), Mater. Res. Bull. 20, 1181 (1985).

[31] D. Lançon, H. C. Walker, E. Ressouche, B. Ouladdiaf, K. C. Rule, G. J. McIntyre, T. J. Hicks, H. M. Rønnow, and A. R. Wildes, Magnetic structure and magnon dynamics of the quasi-two-dimensional antiferromagnet $FePS_3$, Phys. Rev. B 94, 214407 (2016).

[32] X. Wang, Y. Feng, K. Dou, S. Chai, Y. Dai, B. Huang, P. Wang, and Y. Ma, Magnetically Switchable Ferroelastic Phase Transition in Two-Dimensional Multiferroics, Small 22, e12933 (2026).

[33] M. Amirabbasi and P. Kratzer, Orbital and magnetic ordering in single-layer $FePS_3$: A DFT+U study, Phys. Rev. B 107, 024401 (2023).

[34] M. Amirabbasi and P. Kratzer, Effect of biquadratic magnetic exchange interaction in the 2D antiferromagnets $M$ $PS_3$ ($M$ = Mn, Fe, Co, Ni), Phys. Rev. Materials 8, 084005 (2024).

[35] J. Yang, C. Fang, and Z.-X. Liu, Symmetry-protected nodal points and nodal lines in magnetic materials, Phys. Rev. B 103, 245141 (2021).

[36] V. M. Edelstein, Spin polarization of conduction electrons induced by electric current in two-dimensional asymmetric electron systems, Solid State Commun. 73, 233 (1990).

[37] M. Naka, S. Hayami, H. Kusunose, Y. Yanagi, Y. Motome, and H. Seo, Spin current generation in organic

antiferromagnets, Nat. Commun. 10, 4305 (2019).

[38] R. González-Hernández, L. Šmejkal, K. Výborný, Y. Yahagi, J. Sinova, T. s. Jungwirth, and J. Železný, Efficient Electrical Spin Splitter Based on Nonrelativistic Collinear Antiferromagnetism, Phys. Rev. Lett. 126, 127701 (2021).